\documentclass[RNAAS]{aastex631}

\usepackage{xurl}
\usepackage{enumitem}
\setlist{itemsep=0pt, topsep=3pt}
\newcommand{\specforge}{\texttt{specforge\_4MOST}}
\newcommand{\kms}{km\,s$^{-1}$}

\begin{document}

\title{Independent Verification of Public 4MOST Data and of the 4MOST Level~1 Products}

\author[0000-0001-5082-9536]{Yuan-Sen Ting}
\affiliation{Department of Astronomy, The Ohio State University, Columbus, OH 43210, USA}
\affiliation{Center for Cosmology and AstroParticle Physics (CCAPP), The Ohio State University, Columbus, OH 43210, USA}
\affiliation{Max-Planck-Institut f\"ur Astronomie, K\"onigstuhl 17, D-69117 Heidelberg, Germany}
\affiliation{Asia School of Business, No. 1 \& 11, Jalan Dato Onn, 50480 Kuala Lumpur, Malaysia}

\author[0009-0004-9592-2311]{Serat M. Saad}
\affiliation{Department of Astronomy, The Ohio State University, Columbus, OH 43210, USA}
\affiliation{Center for Cosmology and AstroParticle Physics (CCAPP), The Ohio State University, Columbus, OH 43210, USA}

\begin{abstract}
The raw frames of the 4MOST surveys are public in the ESO archive from the night they are taken. We present \specforge, an open-source pipeline that reduces them to calibrated (Level~1) spectra with public inputs only. We use it to check the first nights and, after the first data release (DR0), to test the consortium spectra. On the first four public nights, the high-resolution velocity zero point against Gaia DR4 is $-0.083\pm0.008$\,\kms\ (statistical). The relative flux of bright stars agrees with Gaia XP to a median rms of 1.9 to 2.6 per cent per night and spectrograph.
\end{abstract}

\section{Public data and an independent reduction}

4MOST \citep{dejong2019} is the fibre-fed survey facility on the VISTA telescope at Paranal. It takes 2,436 spectra at a time in a field of 4.2 square degrees. It has one high-resolution spectrograph (HRS) and two low-resolution spectrographs (LRS), each with a blue, a green and a red arm. From 2026 November 26, the raw frames and calibrations enter the ESO Science Archive each night without a proprietary period. The consortium pipeline turns them into calibrated spectra (Level~1, L1), which stay proprietary until DR0.

A reduction with its own code and calibrations gives two tests. From the first nights, it shows the quality of the data. After DR0, a comparison spectrum by spectrum tests both pipelines. Because they share no code, a difference shows a problem in one of them or in the data.

We wrote \specforge\ for these tests. The work started with a modern version of CarPy, the pipeline of the MIKE echelle spectrograph \citep{kelson2003}. We tested the new code on fibre spectra of the Gaia-ESO survey \citep{gilmore2022} before the port to 4MOST. Its inputs are the public raw frames, the public 4MOST User Manual, public line lists and public catalogues. The only catalogue in the reduction is Gaia, for the flux calibration.

\section{The pipeline}

\begin{figure*}[t!]
\centering
\includegraphics[width=0.93\textwidth]{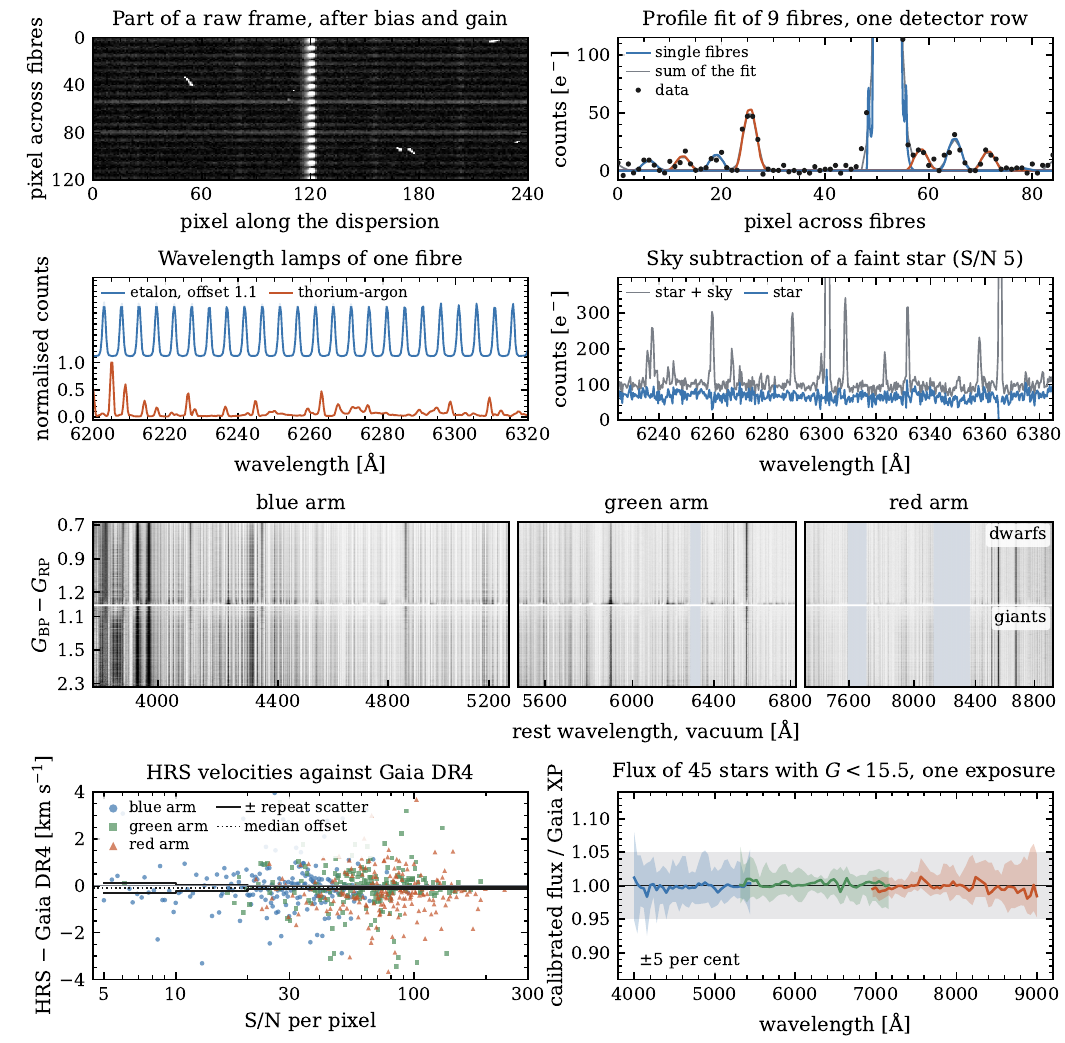}
\caption{Top: steps 1 to 4 in the green arm of LRS-A. Middle: rest-frame LRS spectra of 600 dwarfs and 600 giants with S/N above 60 in the green arm from 2026 November 30 to December 4, ordered by Gaia DR4 colour and split by absolute magnitude, with the telluric bands in grey. Bottom: 650 of 18,149 single-arm HRS velocities (per star and night, 41 outside the plot), with the repeat scatter of all arms together and the median offset of 6,103 stars, and the flux of one LRS-A exposure (median and 16 to 84 per cent range).}
\label{fig:1}
\end{figure*}

The pipeline reduces the nine arms in the same six steps (steps 1 to 4 in Figure~\ref{fig:1}, top).
\begin{enumerate}
\item Remove the bias, apply the gain of each amplifier and mask bad pixels. Trace the fibres on the lamp flats and match them to the 824 slit positions of each spectrograph (812 science and 12 calibration fibres).
\item Subtract the scattered light. Fit the profiles of all fibres together, because the wide wings of fibres 6.5 pixels apart overlap. The model of these wings keeps the light of a bright star out of nearby fibres.
\item Calibrate the wavelengths with the regular lines of a Fabry-Perot etalon, tied to a thorium-argon lamp. In the science exposures, the calibration fibres carry the etalon light and give the spectrograph drift.
\item Subtract the sky with a spline model of the sky fibres \citep{kelson2003}. The sky lines give the throughput, the wavelength shift and the line width of each fibre.
\item Calibrate the relative flux with the stars of the same exposure that have Gaia XP (low-resolution) spectra. LRS exposures with fewer than nine such stars take the calibration of the nearest exposure.
\item Write the spectra with errors and quality flags. Also write L1 containers in the layout of the User Manual, for a direct comparison with DR0.
\end{enumerate}

The products are L1 spectra, without stellar parameters. We measure velocities only for the tests, with a fit of synthetic spectra from Payne Zero \citep{tingkim2026}. The reduction is reproducible. Two runs of one night on different nodes gave identical products.

\section{Verification}

The tests use all 90 science exposures of the first four public nights, 2026 November 26 to 29 (Figure~\ref{fig:1}, bottom).
\begin{itemize}
\item The median rms error of the wavelength zero point per fibre and exposure is 0.004 to 0.025 pixel in the arms with sky lines.
\item In consecutive exposures, all arms together give velocities to 0.22\,\kms\ or better for HRS at S/N above 5. For LRS at S/N above 10, they give 0.46\,\kms\ or better.
\item Against Gaia DR4 \citep{gaiadr4}, the HRS velocity zero point is $-0.083\pm0.008$\,\kms\ (statistical, 6,103 stars with Gaia errors below 1\,\kms). The two LRS give $-0.13$ and $+0.01$\,\kms. Single arms are within 0.22\,\kms.
\item For stars with $G<15.5$, the relative flux differs from Gaia XP by a median rms of 1.9 to 2.6 per cent. The values are per night and spectrograph, with S/N above 20 in HRS.
\item In all 810 arm exposures, the residuals in the sky fibres agree with the errors of the products (reduced $\chi^2$ of 0.84 to 1.11).
\item The median S/N per arm is 0.89 to 1.08 times the prediction of the 4MOST exposure time calculator for the measured image size.
\item Consecutive exposures differ by 0.98 to 1.01 times their flux errors. For template temperatures of 4000 to 6500\,K, they differ by 0.82 to 1.16 times their velocity errors.
\item In each exposure, at least 97.5 per cent of the target fibres give a valid spectrum.
\end{itemize}

Redshifts of galaxies from their emission lines agree with DESI DR1 \citep{desidr1} to $+0.5\pm0.6$\,\kms\ (1,516 galaxies) and with SDSS DR17 \citep{abdurrouf2022} to $-1.1\pm1.6$\,\kms\ (369 galaxies). For six single lines in at least 64 HRS stars each, the median equivalent widths agree with GALAH DR4 \citep{buder2025} within 3 per cent.

We tuned the pipeline on the same four nights, all in bright time. The results can change for later nights and in dark time. Stars beyond 1.15 degrees from the field centre are 7 per cent too faint. Their flux has slopes of 2 to 3 per cent in an arm. For the HRS blue fibres, which have no sky lines, the zero-point scatter is below 0.021 pixel. The velocity zero point depends on the templates by up to 1\,\kms. Above S/N 50, single HRS arms scatter by 1.3 to 2.4 times their velocity errors. Without pixel covariance in the L1 containers, errors of sums over their pixels are too small by up to a factor of 1.26.

\section{Outlook}

The consortium pipeline, with its instrument knowledge and calibration data, will remain the reference for the survey. For DR0, a command of the package compares our spectra with the official L1 containers, matched by raw frame and fibre. For each pair, it gives the differences in velocity, flux, S/N, sky and valid pixels. 4MOST and ESO publish the raw frames each night, which made our reduction possible. Because the code and the tests are also public (\url{https://github.com/tingyuansen/specforge_4MOST}), any group can repeat them.

\begin{acknowledgments}
The Max Planck Institute for Astronomy supported this research. Based on observations collected at the European Organisation for Astronomical Research in the Southern Hemisphere under ESO programmes 116.29EL.002, 116.29EL.003, 60.A-9821(A) and ESO.QM0S.001. We used data from Gaia (ESA/Gaia/DPAC), GALAH, SDSS and DESI. AI agents, Fable 5 to 5.2 and Opus 5.5 (Anthropic) and Gemini 4 Neon (Google), wrote the code under our direction. We wrote the first draft of this note, which Fable 5.2 and Opus 5.5 (Anthropic) edited.
\end{acknowledgments}

\bibliography{Manuscript}
\bibliographystyle{aasjournal}

\end{document}